\documentclass[preprintnumbers,10pt,nofootinbib]{revtex4}

\usepackage{amsmath,latexsym,amssymb,amsfonts}
\usepackage[pdftex]{color,graphicx}
\usepackage{bm}
\usepackage[normalem]{ulem}

\begin{document}


\title{\textbf{\textit{Opening a Great Portal}: entanglement-changing process\\ by Euclidean wormholes in anti-de Sitter space}}

\author{
Pisin Chen$^{a,b,c,d}$\footnote{{\tt pisinchen@phys.ntu.edu.tw}}
}
\author{
Kuan-Nan Lin$^{e}$\footnote{{\tt knlinphy@gmail.com}}
}
\author{
Wei-Chen Lin$^{f}$\footnote{{\tt archennlin@gmail.com}}
}
\author{
Dong-han Yeom$^{a,g,h}$\footnote{{\tt innocent.yeom@gmail.com}}
}

\affiliation{
$^{a}$Leung Center for Cosmology and Particle Astrophysics, National Taiwan University, Taipei 10617, Taiwan\\
$^{b}$Department of Physics and Center for Theoretical Sciences, National Taiwan University, Taipei 10617, Taiwan\\
$^{c}$Graduate Institute of Astrophysics, National Taiwan University, Taipei 10617, Taiwan\\
$^{d}$Kavli Institute for Particle Astrophysics and Cosmology,
SLAC National Accelerator Laboratory, Stanford University, Stanford, California 94305, USA\\
$^{e}$Asia Pacific Center for Theoretical Physics (APCTP), Pohang, 37673, Republic of Korea\\
$^{f}$Department of Science Education, Ewha Womans University, Seoul 03760, Republic of Korea\\
$^{g}$Department of Physics Education, Pusan National University, Busan 46241, Republic of Korea\\
$^{h}$Research Center for Dielectric and Advanced Matter Physics, Pusan National University, Busan 46241, Republic of Korea
}

\begin{abstract}
We first observe two analytic continuations of Euclidean solutions with a positive cosmological constant. One way is to analytically continue to Lorentzian de Sitter space, while the other is to analytically continue to Euclidean anti-de Sitter space. These two analytic continuations are also applicable to Euclidean wormholes. Since this Euclidean wormhole can connect two asymptotic anti-de Sitter boundaries, this instanton can explain the interaction between two anti-de Sitter boundaries; hence, a 2-to-2 scattering problem can be well-defined, and the Euclidean instantons can be a good approximation of this process. This explains that the Euclidean path integral provides a mechanism for two boundaries to interact, thereby increasing or decreasing their entanglement. For the fuzzy Euclidean wormholes considered here, our semiclassical comparison suggests a possible entanglement-decreasing channel. As a qualitative application, we consider a two-sided black hole whose entanglement has reached saturation and discuss the possibility that Euclidean wormhole contributions may induce fluctuations around this value or even lead to a systematic decrease. Euclidean wormholes can open a portal between two asymptotic boundaries and offer an intriguing clue to the information loss paradox of black holes.
\end{abstract}

\maketitle

\newpage

\tableofcontents

\newpage

\section{Introduction}

The entanglement entropy is one of the most important concepts in modern theoretical physics \cite{Lloyd:1988cn}. In quantum gravity, entanglement entropy is crucial for understanding the theory's consistency \cite{Page:1993wv,Page:1993df}, especially in the context of evaporating black holes \cite{Hawking:1975vcx}. If we can compute the desired entanglement entropy, the so-called Page curve, it could explain the unitary evolution of black holes, consistent with the unitarity of quantum mechanics, and eventually resolve the black hole information-loss paradox. Recently, the string theory community proposed an interesting idea for evaluating the entanglement entropy \cite{Almheiri:2019hni,Almheiri:2019qdq}, but it remains unclear what dynamical mechanism carries information from inside to outside the event horizon \cite{Chen:2022eim,Chen:2022ric}.

One way to approach this problem is to use a non-perturbative method \cite{DeWitt:1967yk}. The global wave function of the entire spacetime can provide non-perturbative, perhaps also non-local\footnote{Here, we mean the non-locality such that two distant places can interact with each other; however, in the context of the Euclidean path integral, the entire hypersurface is evolving through the propagator, and the detailed internal mechanism is hidden within the Euclidean domain. If we regard the Euclidean path integral as a mathematical tool of a consistent quantum field theory, we can expect a hypersurface to evolve consistently into another. Hence, our non-locality apparently arises from hidden Euclidean propagation, but it does not actually violate known local quantum field theory.}, effects, and this will shed some light on the dynamical understanding of the entanglement entropy, for example, explaining the topology change \cite{Hawking:2005kf}. To introduce non-perturbative effects, the most conservative approach is to follow canonical quantization, write down the Wheeler-DeWitt equation \cite{DeWitt:1967yk}, and solve it in some way. It is not easy to solve the equation, but the Euclidean path integral is a good formal solution to the Wheeler-DeWitt equation \cite{Hartle:1983ai}; by approximating the path integral with instantons, equivalently, using the steepest-descent approximation, we can understand the brief dynamics of the wave function, at least approximately \cite{Sasaki:2014spa,Chen:2015lbp,Chen:2017suz}. 

In this paper, we will focus on non-perturbative interactions between two asymptotic anti-de Sitter boundaries. We can be sure that the dynamics in anti-de Sitter space is unitary, thanks to the AdS/CFT correspondence \cite{Maldacena:1997re}. However, the AdS/CFT correspondence alone does not provide the mechanism to ensure this; we may need specific non-perturbative, non-local interactions between the two boundaries. In this paper, we assert that we can construct a steepest-descent that explains the interaction between two asymptotic anti-de Sitter boundaries.

How can we construct this? The hint is in the observation of the \textit{holographic no-boundary measure} \cite{Hertog:2011ky,Hartle:2012qb}. According to this work, the authors argued that a no-boundary universe \cite{Hartle:2008ng,Yeom:2021twr} -- starting from a compact Euclidean de Sitter space, which is analytically continued to a Lorentzian de Sitter space -- can be understood as a Euclidean anti-de Sitter space by choosing a different contour in the complex time plane. Comparing the two contours, the endpoints differ, and this can be understood as a contribution at infinity; otherwise, it is a counterterm induced by the no-boundary wave function. Of course, this Euclidean anti-de Sitter space itself corresponds to a pure state.

However, one interesting observation is that the no-boundary instantons can be extended to \textit{Euclidean wormholes}. The no-boundary instanton requires a specific condition on matter fields \cite{Hartle:2008ng}, but if we generalize it, one can introduce Euclidean wormholes, although we can still analytically continue to \textit{two} classicalized Lorentzian de Sitter spacetimes by choosing a proper complex time contour \cite{Chen:2016ask,Chen:2017qeh,Chen:2019cmw}. This is a very natural generalization of the no-boundary instanton. Then, one can ask the question: likewise, the no-boundary instanton, for a given Euclidean wormhole, can we find a steepest-descent path that connects two asymptotic anti-de Sitter boundaries? In this paper, we argue that this is true.

This observation has profound implications. This explains that quantum effects might disconnect two connected anti-de Sitter boundaries, and vice versa \cite{Arkani-Hamed:2007cpn,Marolf:2025evo}. We can also compute the entanglement entropy between two boundaries for a given Euclidean wormhole geometry \cite{Chen:2024ckx,Chen:2025kwx}; hence, such a process may explain either an increase or a decrease in entanglement entropy. This process is non-local and thus can open a new portal for explaining information transfer between two non-local boundaries. As a possible application, we consider a two-sided black hole that has approached a state of saturated entanglement and explore whether non-perturbative wormhole contributions could modify its subsequent entanglement structure. Our aim is to illustrate possible scenarios, rather than to calculate the time evolution of the entropy.

This paper is organized as follows. In Sec.~\ref{sec:pre}, we revisit the idea of the holographic no-boundary measure; the main message is that for a given no-boundary instanton, there can be a dual point of view: this is a steepest-descent of a Lorentzian de Sitter space or a Euclidean anti-de Sitter space. In Sec.~\ref{sec:two}, we extend this concept to complexified Euclidean wormholes, so-called \textit{fuzzy Euclidean wormholes}. We confirm that Euclidean wormholes can be analytically continued dually to either two Lorentzian de Sitter universes or two Euclidean anti-de Sitter boundaries. Using this steepest-descent interpretation, in Sec.~\ref{sec:sca}, we extend the Euclidean path integral to the 2-to-2 scattering problem. Based on this, in Sec.~\ref{sec:ent}, we discuss how this 2-to-2 scattering can account for changes in entanglement entropy, compare the relative semiclassical weights, and illustrate possible implications for a two-sided black hole near entanglement saturation. Finally, in Sec.~\ref{sec:dis}, we summarize our results and discuss possible future research topics.

\section{\label{sec:pre}Preliminary: holographic no-boundary measure}

In this section, we revisit the holographic no-boundary measure \cite{Hertog:2011ky,Hartle:2012qb}. The Euclidean compact instanton with a positive cosmological constant can be analytically continued in two ways: along the Lorentzian de Sitter space and along the Euclidean anti-de Sitter space. We constructively discuss mathematical details.

\subsection{Euclidean path integral with Einstein gravity}

We consider the Euclidean path integral from one boundary $(h_{ab}^{\mathrm{i}}, \chi^{\mathrm{i}})$ to the other boundary $(h_{ab}^{\mathrm{f}}, \chi^{\mathrm{f}})$ \cite{Hartle:1983ai,Hartle:2015bna}:
\begin{eqnarray}
\Psi \left[ h_{ab}^{\mathrm{f}}, \chi^{\mathrm{f}}; h_{ab}^{\mathrm{i}}, \chi^{\mathrm{i}} \right] = \int \mathcal{D}g\mathcal{D}\phi \;\; e^{-S_{\mathrm{E}}[g,\phi]},
\end{eqnarray}
where $h_{\mu\nu}$ and $\chi$ are the boundary values of the Euclidean metric $g_{\mu\nu}$ and the matter field $\phi$, and the path integral is summing over all geometries that connect from one boundary $(h_{ab}^{\mathrm{i}}, \chi^{\mathrm{i}})$ to another boundary $(h_{ab}^{\mathrm{f}}, \chi^{\mathrm{f}})$.

This will be approximated by steepest-descents, or equivalently, the Euclidean on-shell histories. In general, due to Wick rotations, we require that all functions be complex-valued. These complex-valued instantons are called \textit{fuzzy instantons} \cite{Hartle:2008ng}. In addition, not all fuzzy instantons are relevant to universe creation. After a long Lorentzian time, the manifold should be smoothly connected to the observer, which is assumed to be classical. The intuitive meaning of \textit{classicality} is that when we solve on-shell Euclidean equations, although we introduce complex-valued functions, these \textit{complex-valued functions should approach real-valued functions} after Wick rotation and after a sufficient Lorentzian time \cite{Yeom:2021twr,Hwang:2014vba}.

In this paper, we consider the following action
\begin{eqnarray}
S = \int \sqrt{-g}dx^{4} \left[ \frac{R}{16\pi} - \frac{1}{2} \left(\nabla \phi\right)^{2} - V(\phi) \right].
\end{eqnarray}
In addition, we give the Euclidean minisuperspace metric as
\begin{eqnarray}
ds^{2}_{\mathrm{E}} = d\tau^{2} + a^{2}(\tau) d\Omega_{3}^{2}.
\end{eqnarray}
Then the equations of motion that we have to satisfy are as follows ($\dot{~}=d/d\tau$):
\begin{eqnarray}
\dot{a}^{2} - 1 - \frac{8\pi a^{2}}{3} \left( \frac{\dot{\phi}^{2}}{2} - V \right) &=& 0,\\
\ddot{\phi} + 3 \frac{\dot{a}}{a} \dot{\phi} - V' &=& 0, \\
\frac{\ddot{a}}{a} + \frac{8\pi}{3}\left( \dot{\phi}^{2} + V \right) &=& 0.
\end{eqnarray}

\begin{figure}[h]
\begin{center}
\includegraphics[scale=0.7]{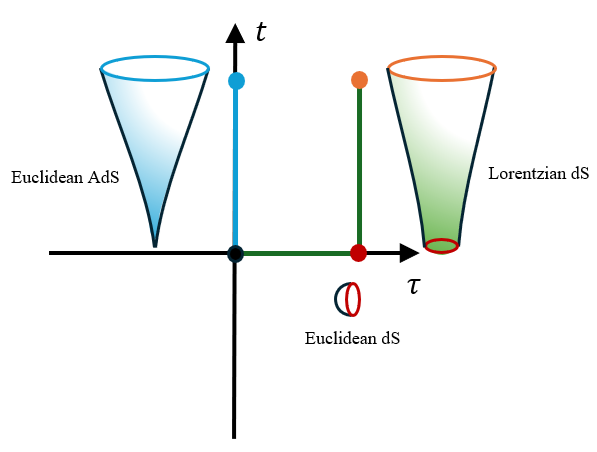}
\caption{\label{fig:fig1}Analytic continuation of the Euclidean de Sitter instanton on the complex time plane, where the green contour denotes the Euclidean de Sitter-Lorentzian de Sitter analytic continuation, while the blue contour denotes the Euclidean anti-de Sitter metric. The red point and red ellipses correspond to the Wick rotation point. The blue/orange dots and ellipses correspond to the boundary of the Euclidean anti-de Sitter and of the Lorentzian de Sitter, respectively.}
\end{center}
\end{figure}

\subsection{Analytic continuations of de Sitter space}

If there is no initial boundary $(h_{ab}^{\mathrm{i}}, \phi^{\mathrm{i}})$, the wave function has only the final boundary. This is known as the \textit{no-boundary proposal} \cite{Hartle:1983ai}. In this proposal, the Euclidean instanton starts from a compact, regular boundary. One typical example is de Sitter space.

The Euclidean instanton of the de Sitter space is as follows:
\begin{eqnarray}
ds^{2} = + d\tau^{2} + a^{2}\left(\tau \right) \left( d\chi^{2} + \sin^{2} \chi d\Omega_{2}^{2} \right),
\end{eqnarray}
where
\begin{eqnarray}
a(\tau) = \frac{1}{H} \sin H \tau
\end{eqnarray}
and $H^{2} = 8\pi V/3$ and $V = \mathrm{const}$.

There might be two ways of the analytic continuation (Fig.~\ref{fig:fig1}, \cite{Hertog:2011ky,Hartle:2012qb}):\
\begin{itemize}
\item[--] Toward \textit{Lorentzian} de Sitter: introducing $\tau = it + \pi/2H$ (green contour of Fig.~\ref{fig:fig1}), we obtain
\begin{eqnarray}
ds^{2} = - dt^{2} + \frac{1}{H^{2}} \cosh^{2} Ht \left( d\chi^{2} + \sin^{2} \chi d\Omega_{2}^{2} \right).
\end{eqnarray}
This is the typical homogeneous analytic continuation toward the Lorentzian de Sitter space.
\item[--] Toward \textit{Euclidean} anti-de Sitter: introducing $\tau = it$ (blue contour of Fig.~\ref{fig:fig1}), we obtain
\begin{eqnarray}
ds^{2} = - dt^{2} - \frac{1}{H^{2}} \sinh^{2} Ht \left( d\chi^{2} + \sin^{2} \chi d\Omega_{2}^{2} \right).
\end{eqnarray}
This geometry describes Euclidean anti-de Sitter space.
\end{itemize}

For the latter case, the analytic continuation toward the (inhomogeneous) Lorentzian anti-de Sitter should rely on the following analytic continuation \cite{Hawking:1998bn,Kang:2017jmq}: introducing $\chi = \pi/2 + iT$, we obtain
\begin{eqnarray}
ds^{2} = - dt^{2} - \frac{1}{H^{2}} \sinh^{2} Ht \left( - dT^{2} + \cosh^{2} T d\Omega_{2}^{2} \right).
\end{eqnarray}
Therefore, $T$ is the temporal direction and $t$, $\theta$, $\varphi$ are spatial directions.

\begin{figure}[h]
\begin{center}
\includegraphics[scale=0.7]{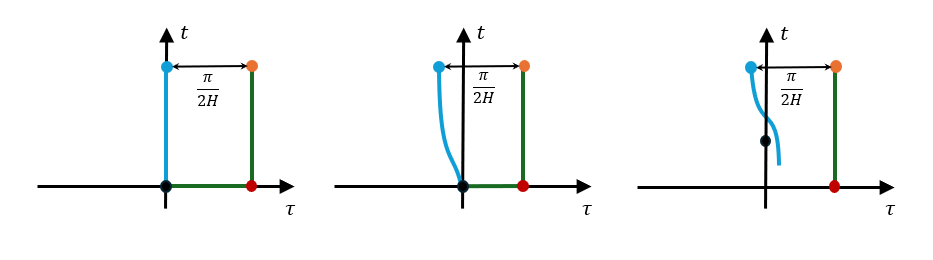}
\caption{\label{fig:fig8}Complex time contours, where the blue curve connects to the Euclidean anti-de Sitter boundary (blue dots) and the green curve connects to the Lorentzian de Sitter boundary (orange dots). Left: the case of pure de Sitter space. Middle: the model with an inflaton field. Right: the Euclidean wormhole case. Black dots denote $a = 0$, which is a branch point for the Euclidean wormhole case (right). For all cases, if the asymptotic vacuum energy is governed by the Hubble parameter $H$, the horizontal distance between the blue and green contours is $\pi/2H$. (For the right figure, we did not draw the contour completely; see Fig.~\ref{fig:fig2}.)}
\end{center}
\end{figure}

This analytic continuation can be generalized even if we include an inflaton field \cite{Hertog:2011ky}. The left panel of Fig.~\ref{fig:fig8} denotes the pure de Sitter case. If we include a scalar field (middle of Fig.~\ref{fig:fig8}), the detailed turning time might be shifted, and every field must be complexified, but as long as the solution is sufficiently classicalized after the late time $t$, eventually the late-time behavior should be consistent with the de Sitter space with $H$. Hence, at late times, the horizontal distance between the asymptotic Euclidean anti-de Sitter boundary (blue dot) and the asymptotic Lorentzian de Sitter boundary (orange dot) is $\pi/2H$.


The two analytic continuations correspond to two different complex contours, and their Euclidean action integral can be interpreted as follows.
\begin{itemize}
\item[--] Contour to Lorentzian de Sitter: The Euclidean action integral becomes
\begin{eqnarray}
\psi \simeq e^{+\frac{\pi}{2H^{2}}}.
\end{eqnarray}
\item[--] Contour to Euclidean anti-de Sitter: The Euclidean action integral over Euclidean anti-de Sitter space is simply infinite; hence, we need to introduce a counterterm to regularize it. Interestingly, the horizontal contribution from $\tau = 0$ to $\tau = \pi/2H$ at $t = \infty$ can provide a natural regularization. After including this regularization term at the boundary of anti-de Sitter, we obtain a finite wave function \cite{Hertog:2011ky,Hartle:2012qb,Lee:2014ufa}:
\begin{eqnarray}\label{eq:psiAdS}
\psi \simeq e^{+\frac{\pi}{2H^{2}}}.
\end{eqnarray}
\end{itemize}

It is important to distinguish the regularized action obtained from the no-boundary prescription from the conventional Euclidean anti-de Sitter action. Following the holographic no-boundary measure \cite{Hertog:2011ky,Hartle:2012qb}, the real part of the no-boundary saddle-point action in the above representation satisfies $\operatorname{Re} I_{\mathrm{NB}}=-I_{\mathrm{AdS}}^{\mathrm{reg}}$, where $I_{\mathrm{AdS}}^{\mathrm{reg}}$ denotes the conventional regularized Euclidean AdS action. Accordingly, Eq.~(\ref{eq:psiAdS}) gives the semiclassical weight of the no-boundary wave function, rather than the conventional Euclidean AdS weight $e^{-I_{\mathrm{AdS}}^{\mathrm{reg}}}$. \par \section{\label{sec:two}Two analytic continuations for Euclidean wormholes}

Now, let us extend this dual interpretation of the no-boundary instantons to the non-compact instantons. One natural extension is to complexify all fields and introduce the velocity of a matter field \cite{Hartle:2008ng}. This allows a fuzzy Euclidean wormhole \cite{Chen:2016ask,Chen:2017qeh,Chen:2019cmw}. In this section, we will revisit the fuzzy Euclidean wormhole solution and numerically confirm that both interpretations remain allowed.

\subsection{Fuzzy Euclidean wormholes revisited}

As one introduces a free scalar field, we need to solve the following equation in the Lorentzian domain:
\begin{eqnarray}\label{eq:solvable}
\frac{\ddot{\phi}}{\dot{\phi}} = - 3 \frac{\dot{a}}{a}.
\end{eqnarray}
This is exactly solvable:
\begin{eqnarray}
\frac{d\phi}{dt} = \frac{\mathcal{A}}{a^{3}}.
\end{eqnarray}
Here, we assume that $\mathcal{A}$ and $a$ are all real-valued. Note that Eq.~(\ref{eq:solvable}) has the same mathematical form for both the Lorentzian and Euclidean domains. Hence, in the Euclidean domain, after imposing the Cauchy-Riemann condition, the consistent solution becomes
\begin{eqnarray}
\frac{d\phi}{d\tau} = - i \frac{\mathcal{A}}{a^{3}}.
\end{eqnarray}
Therefore, the equation for $a$ in Euclidean signature becomes
\begin{eqnarray}\label{eq:Veff}
\dot{a}^{2} + V_{\mathrm{eff}}(a) &=& 0,\\
V_{\mathrm{eff}}(a) &=& - 1 + \frac{8\pi}{3} \left( \frac{\mathcal{A}^{2}}{2a^{4}} + V_{0} a^{2} \right),
\end{eqnarray}
where $V_{\mathrm{eff}}(a) < 0$ is the allowed region in Euclidean signatures. For simplicity, one can define  $a_{0}=(4\pi \mathcal{A}^{2}/3)^{1/4}$ and $\ell = (3/8\pi V_{0})^{1/2}$. Then, there can be two solutions of $V_{\mathrm{eff}}(a)=0$, say $a_{\mathrm{min}}$ and $a_{\mathrm{max}}$, and the Euclidean on-shell solution is allowed between $a_{\mathrm{min}} \leq a \leq a_{\mathrm{max}}$ \cite{Chen:2016ask,Chen:2017qeh,Chen:2019cmw}.

\begin{figure}[h]
\begin{center}
\includegraphics[scale=0.8]{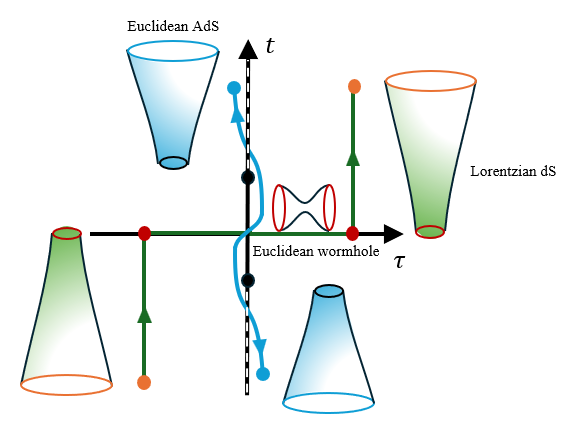}
\caption{\label{fig:fig2}Analytic continuation of Euclidean wormholes. The green contour corresponds to the analytic continuation from a Euclidean wormhole to two universes. The blue contour corresponds to the analytic continuation to two asymptotic Euclidean anti-de Sitter boundaries. The black dots correspond to the branch points on the complex time plane, and the white dashed lines are the branch cuts.}
\end{center}
\end{figure}

\subsection{Analytic continuations}

One considers the Wick rotation $d\tau = i dt$. The metric function should be analytically continued to $a = a_{r} + i a_{i}$. After the Wick rotation, we focus on two specific limits: a real-value-dominated contour or an imaginary-value-dominated contour.
\begin{itemize}
\item[--] If the metric along the contour is real-value dominated (vertical segments of the green contour, where $'$ is a derivative with respect to $t$, in Fig.~\ref{fig:fig2}), the following is satisfied:
\begin{eqnarray}
- a'^{2}_{r} + \left( - 1 +\frac{a_{r}^{2}}{\ell^{2}} + \frac{a_{0}^{4}}{a_{r}^{4}} \right) = 0,
\end{eqnarray}
where the domain of $a$ is $a_{\mathrm{max}} \leq a \leq \infty$. The effective potential structure corresponds to Lorentzian de Sitter; this large-$a$ branch describes Lorentzian contraction to the turning point $a_{\mathrm{max}}$, followed by a bounce and subsequent expansion.
\item[--] If the metric along the contour is imaginary-value dominated (blue contour in Fig.~\ref{fig:fig2}), the following is satisfied:
\begin{eqnarray}
+ a'^{2}_{i} + \left( - 1 - \frac{a_{i}^{2}}{\ell^{2}} + \frac{a_{0}^{4}}{a_{i}^{4}} \right) = 0,
\end{eqnarray}
where the domain of $a$ is $a_{\mathrm{min}} \leq a \leq \infty$. The effective potential structure corresponds to Euclidean anti-de Sitter space.
\end{itemize}

The existence of the late-time Euclidean anti-de Sitter contour is intuitively clear in Fig.~\ref{fig:fig8}. If we turn on the dynamics of the free scalar field, the regular no-boundary $a = 0$ disappears, and a branch point should be located on the $\tau = 0$ axis (black dot to the right of Fig.~\ref{fig:fig8}). In the symmetric limit, Eq.~(\ref{eq:Veff}) implies $a^3\simeq\pm 3ia_0^2(\tau-\tau_\star)$ near $a=0$, where $\tau_\star$ is the location of the branch point. However, at late Lorentzian time, there exists a Lorentzian de Sitter contour, and the system is approximately described by a model with a cosmological constant; hence, as we observed in the no-boundary case \cite{Hertog:2011ky}, we can find a Euclidean anti-de Sitter contour with a horizontal distance $\pi/2H$ (right of Fig.~\ref{fig:fig8}). Interestingly, seeing this requires computing beyond the branch cut, a new point compared to the no-boundary case (which has no branch point).

This argument naturally justifies the existence of the Euclidean anti-de Sitter contour, but, of course, we must confirm the existence by computation. In the next subsection, we confirm the existence of two contours numerically.

\begin{figure}[h]
\begin{center}
\includegraphics[scale=0.65]{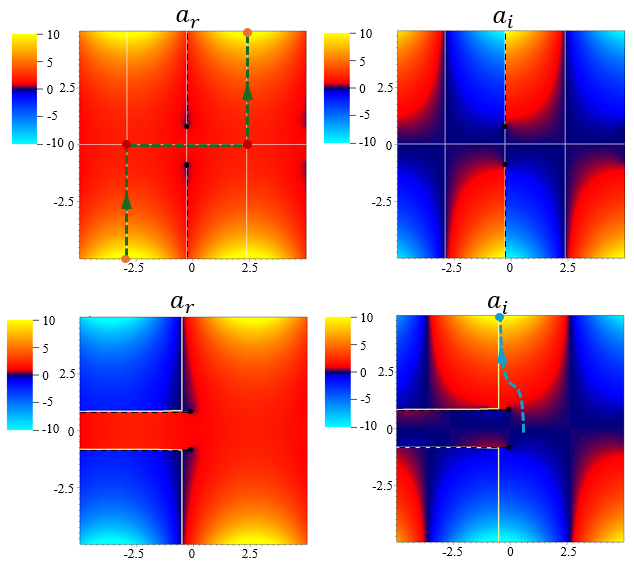}
\caption{\label{fig:fig4}Numerical example ($\zeta = 0.00001$, $\ell = 2$, and $a_{0}=1$) of fuzzy Euclidean wormholes on the complex time plane. The left figures show $a_{r}$, and the right figures show $a_{i}$; the branch points (black dots) and branch cuts (black dashed lines) are indicated. In the upper figures, along the $a_{i} = 0$ contour (white curves), one can find a classicalized ($a_{r}$-dominated) trajectory (green dashed curves) that explains the creation of two universes; in the lower figures, along the $a_{r} = 0$ contour (yellow curves), one can find a classicalized ($a_{i}$-dominated) trajectory (blue dashed curve) that explains the creation of two anti-de Sitter boundaries.}
\end{center}
\end{figure}

\subsection{Numerical examples}

For more generic computations, we introduce the following ansatz \cite{Chen:2016ask,Chen:2017qeh,Chen:2019cmw}:
\begin{eqnarray}
&&a_{r}(0) = a_{\mathrm{min}},\\
&&a_{i}(0) = 0,\\
&&\dot{a}_{r}(0) = \sqrt{\frac{4\pi}{3}} \frac{\mathcal{A}}{a_{\mathrm{min}}^{2}} \sqrt{\sinh{\zeta}\cosh{\zeta}},\\
&&\dot{a}_{i}(0) = \sqrt{\frac{4\pi}{3}} \frac{\mathcal{A}}{a_{\mathrm{min}}^{2}} \sqrt{\sinh{\zeta}\cosh{\zeta}},\\
&&\phi_{r}(0) = 0,\\
&&\phi_{i}(0) = 0,\\
&&\dot{\phi}_{r}(0) = \frac{\mathcal{A}}{a_{\mathrm{min}}^{3}} \sinh{\zeta},\\
&&\dot{\phi}_{i}(0) = \frac{\mathcal{A}}{a_{\mathrm{min}}^{3}} \cosh{\zeta},
\end{eqnarray}
where $\zeta$ is a free parameter. Since there is no potential, the field value of $\phi$ can be chosen arbitrarily. Therefore, the only meaningful variables are $\mathcal{A}$ (or, equivalently, $a_{0}$) and $\zeta$.

Fig.~\ref{fig:fig4} is a numerical example in which we choose parameters: $\zeta = 0.00001$, $\ell = 2$, and $a_{0}=1$, with all figures defined on the complex time plane. The left figures are $a_{r}$, and the right figures are $a_{i}$. The difference between the upper and lower figures lies in the choice of branch cuts. The upper figures show the branch point (black dot) and the branch cut (black dashed line), parallel to the $t$ direction, while the lower figures show the same branch point and branch cut, parallel to the $\tau$ direction. In the upper figures, along the $a_{i} = 0$ contour (white curves), one can find a classicalized trajectory (green dashed curves) that explains the creation of two universes (corresponding to green contours in Fig.~\ref{fig:fig2}); in the lower figures, along the $a_{r} = 0$ contour (yellow curves), one can find a classicalized trajectory (blue dashed curve) that explains the creation of two anti-de Sitter boundaries (corresponding to blue contours in Fig.~\ref{fig:fig2}). It is easy to see that along the green dashed contours the real part of the metric dominates, while along the blue dashed contours the imaginary part dominates, as expected.

To summarize, we confirm Fig.~\ref{fig:fig2} once again. This figure represents a conceptual contour of the analytic continuation of Euclidean wormholes. The green contour corresponds to the analytic continuation of a Euclidean wormhole to two universes, where the real part of the metric is dominant. The blue contour corresponds to the analytic continuation to two asymptotic Euclidean anti-de Sitter boundaries, where the imaginary part of the metric dominates. The black dot corresponds to the branch point on the complex time plane; hence, one needs to introduce a branch cut (white dashed line), and the blue curves should cross it.

\section{\label{sec:sca}Scattering problem in anti-de Sitter space}

What is the physical meaning of the Euclidean wormholes and their analytic continuation to the anti-de Sitter boundaries? We will relate this problem to the 2-to-2 scattering problem in asymptotic anti-de Sitter space. Our instanton can serve as a good steepest-descent path that explains non-local interactions between two anti-de Sitter boundaries.

\subsection{Pair-creation of two universes in de Sitter space}

The Euclidean wormhole can be interpreted as the creation of a pair of twin universes from nothing. Hence, one can interpret the wave function as follows: 
\begin{eqnarray}
\left\langle \left( h_{ab}^{\mathrm{f}}, \chi^{\mathrm{f}} \right)_{L} \left( h_{ab}^{\mathrm{f}}, \chi^{\mathrm{f}} \right)_{R} | 0 \right\rangle = \int \mathcal{D}g\mathcal{D}\phi \;\; e^{-S_{\mathrm{E}}[g,\phi]},
\end{eqnarray}
where $h_{\mu\nu}$ and $\chi$ are the boundary values of the Euclidean metric $g_{\mu\nu}$ and the matter field $\phi$, and the path integral is summing over all geometries that connect from one boundary $(h_{ab}^{\mathrm{f}}, \phi^{\mathrm{f}})_{L}$ to another boundary $(h_{ab}^{\mathrm{f}}, \phi^{\mathrm{f}})_{R}$.

\subsection{2-to-2 scattering in asymptotic anti-de Sitter space}

Now, as we observed in the previous section, for a given Euclidean wormhole that explains twin-universe pair creation, there is a corresponding complex contour connecting the two asymptotic Euclidean anti-de Sitter boundaries. We now reinterpret the Euclidean path integral in the context of the scattering problem in anti-de Sitter space.

\begin{figure}[h]
\begin{center}
\includegraphics[scale=0.55]{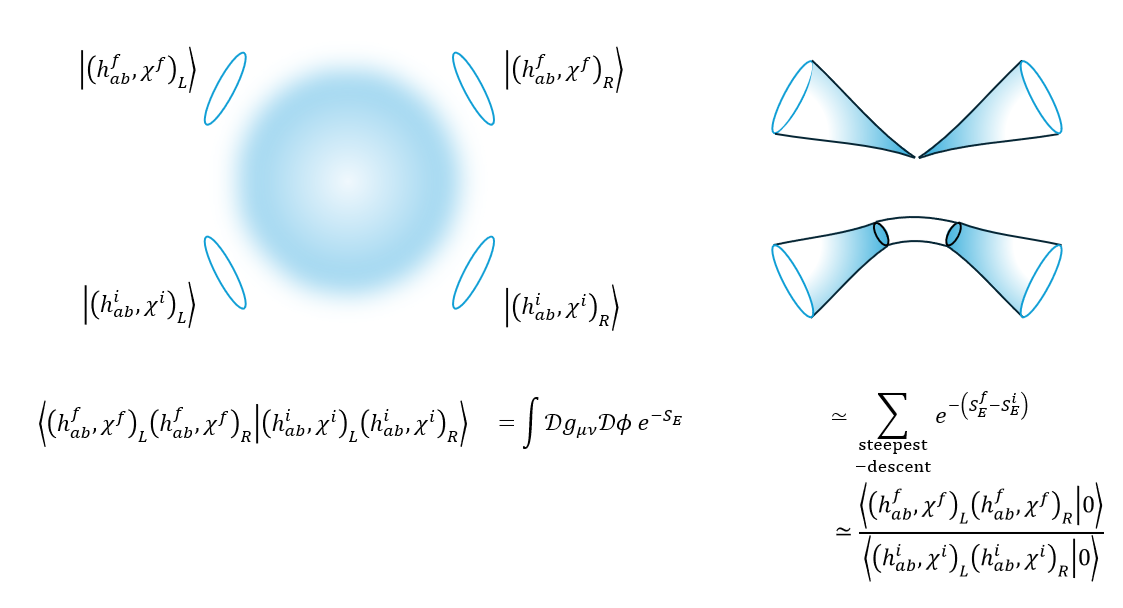}
\caption{\label{fig:fig7}One can interpret the Euclidean wormhole connecting two anti-de Sitter boundaries as contributing to the 2-to-2 scattering problem. Left: the 2-to-2 scattering problem can be formulated as a Euclidean path integral, with the blue circles denoting an anti-de Sitter boundary. Right: after applying the steepest-descent approximation, the probability can be well approximated by the action difference between Euclidean instantons connecting the two boundaries.}
\end{center}
\end{figure}

Let us consider the problem such that there are two asymptotic anti-de Sitter boundaries, where the metric and fields are defined as $(h_{ab}^{\mathrm{i}}, \phi^{\mathrm{i}})_{L}$ and $(h_{ab}^{\mathrm{i}}, \phi^{\mathrm{i}})_{R}$, where $L$ denotes the left boundary and $R$ denotes the right boundary. These two boundaries can interact and result in two asymptotic anti-de Sitter boundaries: $(h_{ab}^{\mathrm{f}}, \phi^{\mathrm{f}})_{L}$ and $(h_{ab}^{\mathrm{f}}, \phi^{\mathrm{f}})_{R}$. This is a typical 2-to-2 scattering problem in anti-de Sitter space.

Now, how can we compute the propagator from the initial two boundaries to the final two boundaries? The Euclidean path integral is the formal answer (left of Fig.~\ref{fig:fig7}):
\begin{eqnarray}\label{eq:kernel}
\left\langle \left( h_{ab}^{\mathrm{f}}, \chi^{\mathrm{f}} \right)_{L} \left( h_{ab}^{\mathrm{f}}, \chi^{\mathrm{f}} \right)_{R} | \left( h_{ab}^{\mathrm{i}}, \chi^{\mathrm{i}} \right)_{L} \left( h_{ab}^{\mathrm{i}}, \chi^{\mathrm{i}} \right)_{R} \right\rangle = \int \mathcal{D}g\mathcal{D}\phi \;\; e^{-S_{\mathrm{E}}[g,\phi]},
\end{eqnarray}
where this integral sums over all Euclidean geometries connecting four boundaries.

The exact computation of this integral is difficult. Instead, we consider the normalized relative amplitude and assume that a single saddle dominates for each of the initial and final configurations:
\begin{eqnarray}\label{eq:sd}
\mathcal{T}_{fi}\equiv\frac{K_{\mathrm{E}}(f,i;T)}{K_{\mathrm{E}}(i,i;T)}\simeq e^{-\left(S_{\mathrm{E}}^{\mathrm{f}}-S_{\mathrm{E}}^{\mathrm{i}}\right)}.
\end{eqnarray}
Here, we assume that the dominant Euclidean saddle-point contributions for the initial and final configurations are disconnected. Hence, the Euclidean steepest-descent connects only between $\left( h_{ab}^{\mathrm{i}}, \chi^{\mathrm{i}} \right)_{L}$ and $\left( h_{ab}^{\mathrm{i}}, \chi^{\mathrm{i}} \right)_{R}$, or $\left( h_{ab}^{\mathrm{f}}, \chi^{\mathrm{f}} \right)_{L}$ and $\left( h_{ab}^{\mathrm{f}}, \chi^{\mathrm{f}} \right)_{R}$, as denoted in the right of Fig.~\ref{fig:fig7}.

An essential assumption in this approximation is that Euclidean evolution is dominated by a unique ground state in the sector of interest, with all other contributions suppressed. Let $i$ and $f$ denote the initial and final two-boundary configurations, respectively. For an effective Euclidean kernel $K_{\mathrm{E}}(f,i;T)=\langle f|e^{-T\hat{H}}|i\rangle$, ground-state dominance at sufficiently large Euclidean evolution parameter $T$ implies $K_{\mathrm{E}}(f,i;T)\simeq e^{-TE_0}\langle f|\Omega\rangle\langle\Omega|i\rangle$, where $|\Omega\rangle$ is the ground state. We assume that the wave function selected by this projection is proportional to the no-boundary wave function, i.e., $\langle q|\Omega\rangle\propto\langle q|0\rangle$ with a common normalization for $q=i,f$. Normalizing the Euclidean transition amplitude with respect to the persistence amplitude of the initial configuration, we obtain (provided $\langle i|\Omega\rangle\neq0$) \begin{equation*} \frac{K_{\mathrm{E}}(f,i;T)}{K_{\mathrm{E}}(i,i;T)}\simeq\frac{\langle f|\Omega\rangle}{\langle i|\Omega\rangle}=\frac{\langle f|0\rangle}{\langle i|0\rangle}. \end{equation*} This is the normalized relative amplitude defined in Eq.~(\ref{eq:sd}), rather than the unnormalized kernel of Eq.~(\ref{eq:kernel}). Its squared modulus gives the relative weight of the final configuration with respect to persistence of the initial configuration in the ground-state-dominated approximation; this does not by itself determine an absolute Lorentzian transition rate. \par As we observed from the analytic continuation to the pair-creation of the twin universe scenario, the Euclidean action integral of the initial part can be interpreted as
\begin{eqnarray}\label{eq:amp-i}
\left\langle \left( h_{ab}^{\mathrm{i}}, \chi^{\mathrm{i}} \right)_{L} \left( h_{ab}^{\mathrm{i}}, \chi^{\mathrm{i}} \right)_{R} | 0 \right\rangle \simeq e^{- S_{\mathrm{E}}^{\mathrm{i}}},
\end{eqnarray}
while that of the final part is
\begin{eqnarray}
\left\langle \left( h_{ab}^{\mathrm{f}}, \chi^{\mathrm{f}} \right)_{L} \left( h_{ab}^{\mathrm{f}}, \chi^{\mathrm{f}} \right)_{R} | 0 \right\rangle \simeq e^{- S_{\mathrm{E}}^{\mathrm{f}}}.
\end{eqnarray}
Therefore,
\begin{eqnarray}\label{eq:ratio}
e^{- \left( S_{\mathrm{E}}^{\mathrm{f}} - S_{\mathrm{E}}^{\mathrm{i}} \right)} \simeq \frac{ \left\langle \left( h_{ab}^{\mathrm{f}}, \chi^{\mathrm{f}} \right)_{L} \left( h_{ab}^{\mathrm{f}}, \chi^{\mathrm{f}} \right)_{R} | 0 \right\rangle }{ \left\langle \left( h_{ab}^{\mathrm{i}}, \chi^{\mathrm{i}} \right)_{L} \left( h_{ab}^{\mathrm{i}}, \chi^{\mathrm{i}} \right)_{R} | 0 \right\rangle }
\end{eqnarray}
is a good approximation of the normalized relative amplitude $\mathcal{T}_{fi}$ for the 2-to-2 scattering problem. The corresponding relative semiclassical probability weight, denoted by $\Gamma_{fi}$, is the squared modulus of this amplitude: $\Gamma_{fi}\equiv |\mathcal{T}_{fi}|^2\simeq e^{-2\operatorname{Re}(S_{\mathrm{E}}^{\mathrm{f}}-S_{\mathrm{E}}^{\mathrm{i}})}$. This weight is relative to persistence of the initial configuration and should not be identified with an absolute transition rate per unit time.

Now, the question is how to compute the Euclidean action of the steepest-descent path that connects two asymptotic anti-de Sitter boundaries. The answer is that, by analytically continuing to de Sitter space and relying on the Euclidean anti-de Sitter cutoff, we can reasonably derive the finite probability contribution from the action integral of the Euclidean wormhole.

\section{\label{sec:ent}Entanglement entropy change via Euclidean wormholes}

So far, we have observed that Euclidean wormholes, and their analytic continuation to Euclidean anti-de Sitter spaces, can be interpreted as the steepest descent of a 2-to-2 scattering process. In this section, we will argue that the entanglement entropy can be changed via this steepest descent. To show this, we need to introduce further degrees of freedom that carry entanglements.

\subsection{Entanglement entropy contribution by Euclidean wormholes}

By turning on perturbations on top of the Euclidean wormhole geometry, one can compute quantum fluctuations. The Euclidean path integral provides a formalism for assigning quantum states to the fluctuations \cite{Halliwell:1984eu,Laflamme:1987mx}. As we extend this formalism to the Euclidean wormhole \cite{Laflamme:1988wg}, if we impose the symmetry between the left and right sides of the wormhole, one can show that the left and right sides must be entangled, and the amount of the entanglement entropy only depends on the shape of the Euclidean wormhole \cite{inprep} (see an explicit example in \cite{Chen:2025kwx} and the Appendix).

When we apply this result to Euclidean anti-de Sitter universes, we make two important assumptions. These two assumptions are motivated by Fig.~\ref{fig:fig2}: the endpoints of de Sitter spaces (orange dots) differ from those of anti-de Sitter spaces (blue dots); hence, the probabilities might differ. If we move the blue dots horizontally to the orange dots in the complex plane, the action contribution corresponds exactly to inserting the counterterms at infinity on the anti-de Sitter boundary. In this sense, we accept the no-boundary regulator technique \cite{Hertog:2011ky,Hartle:2012qb}.
\begin{itemize}
\item[--] The Euclidean action of the asymptotically anti-de Sitter geometry is divergent before regularization. We assume that the no-boundary regularization prescription \cite{Hertog:2011ky,Hartle:2012qb} can be extended to the two-boundary Euclidean wormhole solutions considered here. Under this assumption, the real part of the regularized action in the AdS representation agrees with that of the corresponding compact or wormhole instanton in de Sitter space. Throughout our comparison of fuzzy Euclidean wormholes with disconnected configurations, $S_{\mathrm{wh}}$ and $S_{\mathrm{AdS}}$ refer to the actions defined by this no-boundary prescription, with matching asymptotic boundary data, rather than the conventional Euclidean AdS actions.
\item[--] For the qualitative discussion, we further assume that continuation to EAdS and the corresponding boundary regularization preserve the entanglement entropy of the normalized perturbative state. Thus we identify this entropy with that associated with the Euclidean wormhole. Its preservation is an assumption rather than a consequence of contour deformation alone, as discussed in the Appendix.
\end{itemize}

\begin{figure}[h]
\begin{center}
\includegraphics[scale=0.7]{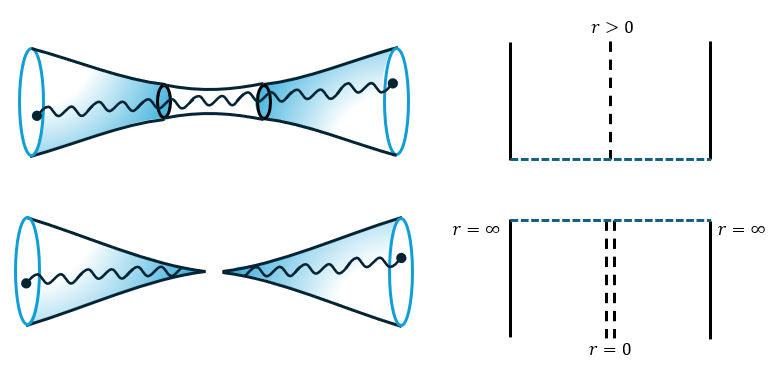}
\caption{\label{fig:fig3}Tunneling between a disentangled universe and an entangled universe. On the left is the Euclidean solution, and on the right is the corresponding Penrose diagram after the inhomogeneous analytic continuation. If the Euclidean wormhole is less preferred than the compact instanton, the bottom-to-top is dominated; if the Euclidean wormhole is preferred over the compact instanton, the top-to-bottom is dominated.}
\end{center}
\end{figure}

\subsection{Probabilistic considerations}

The upper and lower panels of Fig.~\ref{fig:fig3} depict the inhomogeneous analytic continuation of two asymptotic anti-de Sitter spaces \cite{Hawking:1998bn,Kang:2017jmq}: the upper panel shows the connected case, while the lower panel shows the disconnected case. After analytic continuation, the spacelike hypersurface is indicated by the blue dashed line. Hence, Fig.~\ref{fig:fig3} depicts tunneling from two separate asymptotic anti-de Sitter spaces to a connected spacetime with two anti-de Sitter boundaries, but the reverse process is also allowed.

Two disconnected anti-de Sitter spaces are mathematically clearer (lower panel of Fig.~\ref{fig:fig3}), but in the case of the connected two anti-de Sitter boundaries (upper panel of Fig.~\ref{fig:fig3}), after Wick rotation, the non-classical region (complex-valued region) must be naked and appear, although the timelike boundaries are still classical. One may interpret the situation as follows: the geometry of the connected anti-de Sitter boundaries describes the dual picture of two entangled regions.

Hence, if tunneling proceeds from bottom to top in Fig.~\ref{fig:fig3}, entanglement increases. Otherwise, if tunneling proceeds from the top to the bottom in Fig.~\ref{fig:fig3}, entanglement decreases. The question is which process dominates. The answer depends on the probability of each process.
\begin{itemize}
\item[--] \textit{Entanglement-increasing process}: Let us consider the case that the absolute value of the regularized Euclidean action of the top is smaller than that of the bottom:
\begin{eqnarray}
| S_{\mathrm{wh}} | < | S_{\mathrm{AdS}} |.
\end{eqnarray}
All the action values are negative-definite. Therefore, in this case, the bottom (two disconnected anti-de Sitter spaces) is exponentially preferred over the top (connected two anti-de Sitter boundaries). This implies that probabilistically, the initial condition should be the bottom. The physically meaningful tunneling is from bottom to top, while the probability of this process is exponentially suppressed by the factor:
\begin{eqnarray}
\Gamma \simeq e^{- 2( S_{\mathrm{wh}} -  S_{\mathrm{AdS}})}.
\end{eqnarray}
This describes the entanglement-increasing process with an exponentially suppressed probability.

\item[--] \textit{Entanglement-decreasing process}: Let us consider the opposite case such that the absolute value of the regularized Euclidean action of the top is larger than that of the bottom:
\begin{eqnarray}
| S_{\mathrm{AdS}} | < | S_{\mathrm{wh}} |.
\end{eqnarray}
Again, all the action values are negative-definite. Therefore, in this case, the top (connected two anti-de Sitter boundaries) is exponentially preferred over the bottom (two disconnected anti-de Sitter spaces). This implies that probabilistically, the initial condition should be the top. The physically meaningful tunneling is from top to bottom, while the probability of this process is exponentially suppressed by the factor:
\begin{eqnarray}
\Gamma \simeq e^{- 2( S_{\mathrm{AdS}} -  S_{\mathrm{wh}})}.
\end{eqnarray}
This describes the entanglement-decreasing process with an exponentially suppressed probability.
\end{itemize}
The entanglement-increasing process occurs when local interactions dominate, whereas Euclidean wormholes yield non-local interactions with exponentially suppressed contributions \cite{Giddings:1987cg}. Hence, the local operators will have exponentially suppressed non-local contributions; after integrating over all contributions, the local operators must be redefined, as Coleman once observed \cite{Coleman:1988tj}. On the other hand, for the entanglement-decreasing process, we do not need to include non-local contributions because the wormhole contributions are already dominant, and hence, the bare action already includes wormhole effects from the beginning.

\begin{figure}[h]
\begin{center}
\includegraphics[scale=0.5]{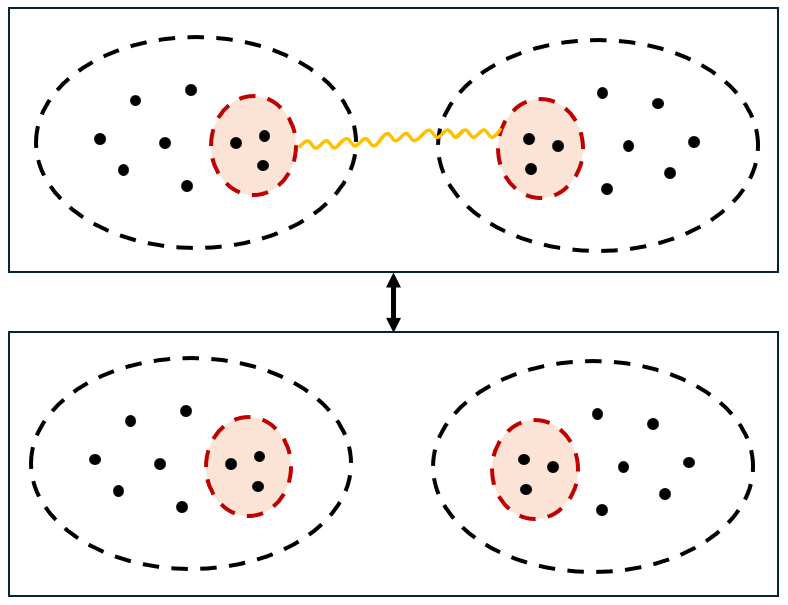}
\caption{\label{fig:fig5}Consider two disconnected systems. If some of the entangled subsystems (red dashed circles) can be approximately described as an asymptotic anti-de Sitter space, our complex time contour—or equivalently the corresponding geometry—connects two red dashed curves. The Euclidean path integral, as well as our instanton computations, can describe transitions from top to bottom and vice versa.}
\end{center}
\end{figure}

\subsection{Entanglement exchanging process}

Consider two entangled systems in anti-de Sitter spacetime. For example, consider the two asymptotic infinities of a two-sided black hole in anti-de Sitter space (Fig.~\ref{fig:fig5}). Let us define the two infinities to have the following quantum states:
\begin{eqnarray}
\left| \left( h_{ab}^{\mathrm{i}}, \chi^{\mathrm{i}} \right)_{L}, \,\{ \phi^{j}\}_{L} \right\rangle,
\end{eqnarray}
and
\begin{eqnarray}
\left| \left( h_{ab}^{\mathrm{i}}, \chi^{\mathrm{i}} \right)_{R}, \,\{ \phi^{j}\}_{R} \right\rangle,
\end{eqnarray}
where $\{ \phi^{j}\}_{L,R}$ with $j = 1, ..., j_{\mathrm{max}}^{L,R}$ denotes particle states of freedom defined at infinity.

We select several pairs of entangled particles (red dashed circles of Fig.~\ref{fig:fig5}), say $\{ \phi^{k} \}_{L,R}$, where $k = 1, ..., k_{\mathrm{max}}^{L,R}$ ($k_{\mathrm{max}}^{L,R} < j_{\mathrm{max}}^{L,R}$). Here, we assume as follows:
\begin{itemize}
\item[--] \textit{Symmetry}: the entangled particles on the left and right sides, $\{ \phi^{k} \}_{L,R}$, are symmetric because our Euclidean wormholes can create symmetric entangled states. Hence, if two subsystems are entangled but their quantum states are not symmetric, e.g., $j_{\mathrm{max}}^{L}\neq j_{\mathrm{max}}^{R}$, our assertions do not hold. Therefore, one can further say that \textit{entanglements select a wormhole}; if the entanglement is not symmetric, we cannot find a wormhole connecting two boundaries.
\item[--] \textit{Separability}: the entangled particles in the red dashed circles form a separable state with respect to the other particles. In addition, we assume that the following approximation is a good approximation:
\begin{eqnarray}
&&\left\langle \left( h_{ab}^{\mathrm{i}}, \chi^{\mathrm{i}} \right)_{L}, \,\{ \phi^{j = 1, ..., j_{\mathrm{max}}^{L}}\}_{L}\,, \left( h_{ab}^{\mathrm{i}}, \chi^{\mathrm{i}} \right)_{R}, \,\{ \phi^{j = 1, ..., j_{\mathrm{max}}^{R}}\}_{R} | 0 \right\rangle \nonumber \\ 
&\simeq&
\left\langle \left( h_{ab}^{\mathrm{i}}, \chi^{\mathrm{i}} \right)_{L}, \,\{ \phi^{k = 1, ..., k_{\mathrm{max}}^{L}}\}_{L}\,, \left( h_{ab}^{\mathrm{i}}, \chi^{\mathrm{i}} \right)_{R}, \,\{ \phi^{k = 1, ..., k_{\mathrm{max}}^{R}}\}_{R} | 0 \right\rangle.
\end{eqnarray}
\end{itemize}

Under these assumptions, these red dashed circles can be approximated by the asymptotic anti-de Sitter spacetime (Fig.~\ref{fig:fig3}). We note, however, that our wormhole solutions are $O(4)$ symmetric, so that each asymptotic Euclidean anti-de Sitter boundary is a round $S^{3}$, whereas each asymptotic region of a two-sided black hole in anti-de Sitter space has the boundary $\mathbb{R} \times S^{2}$ (or $S^{1} \times S^{2}$ for the Euclidean black hole). Hence, identifying the red dashed regions with the asymptotic regions of our solutions is an approximation at the level of the semiclassical weights; we regard this as a reasonable embedding, although a more faithful treatment may be required, which we leave for future work. Our contour in the Euclidean wormhole connects one circle to another. This contour, or equivalently, complex-valued geometry, is a steepest-descent of the Euclidean path integral. Hence, the Euclidean path integral, or the Euclidean propagator, describes a transition from top to bottom or from bottom to top in Fig.~\ref{fig:fig3} and in Fig.~\ref{fig:fig5}.

\subsection{Physical implications}

These tunneling channels suggest possible processes that increase or decrease entanglement between two entangled systems. The relative semiclassical weights of the connected and disconnected configurations depend on the wormhole model. For the fuzzy Euclidean wormholes, the connected configuration is favored in our prescription, motivating consideration of an entanglement-decreasing channel, since \cite{Chen:2016ask,Chen:2017qeh,Chen:2019cmw}
\begin{eqnarray}\label{eq:int}
\frac{S_{\mathrm{AdS}} - S_{\mathrm{wh}}}{\pi \ell^{2}} \simeq 0.16 \left( \frac{a_{0}}{\ell} \right)^{5/2} > 0,
\end{eqnarray}
where $\ell = 1/H$. Here we use the full-period on-shell action integral for the two-boundary saddle as the amplitude action in Eqs.~(\ref{eq:amp-i})--(\ref{eq:ratio}); its real action difference must be doubled when forming the relative probability weight. On the other hand, for the thin-shell Euclidean wormholes \cite{Kang:2017jmq}, the disconnected configuration is favored,\footnote{For thin-shell Euclidean wormholes with shell tension $\sigma$, one finds $(S_{\mathrm{wh}} - S_{\mathrm{AdS}})/\pi \ell^{2} = 2\pi |\sigma| \ell/\sqrt{4\pi^{2} \sigma^{2} \ell^{2} - 1} - 1$, which is always positive for $2\pi |\sigma| \ell > 1$ \cite{Kang:2017jmq}. This result was originally obtained using the conventional Euclidean AdS action with background subtraction, rather than the no-boundary prescription used in Eq.~(\ref{eq:int}). A direct comparison within the latter prescription would require a corresponding analytic continuation of the thin-shell solution; we therefore quote it only as an illustration of a different wormhole model and prescription. In the original thin-shell calculation, this difference is already defined as the probability exponent for the tunneling process; we do not multiply it by a further factor of two.} and the corresponding entanglement-increasing process is suppressed. In the large $\ell$ limit with fixed $\sigma \ell = \mathcal{O}(1)$, approximately,
\begin{eqnarray}
\Gamma \propto e^{- \alpha \pi \ell^{2}},
\end{eqnarray}
where $\alpha \sim \mathcal{O} (1)$. Another entanglement-increasing Euclidean wormhole model was provided by Giddings and Strominger \cite{Giddings:1987cg}. Intuitively, in these models a larger Euclidean wormhole volume suggests that the connected configuration is favored, whereas a larger volume of the compact instantons suggests the opposite. This comparison motivates consideration of an entanglement-decreasing or entanglement-increasing channel, respectively, without establishing its dynamical dominance.

As a qualitative application, consider a two-sided black hole in anti-de Sitter space that undergoes a preparation or relaxation process during which the relevant entanglement grows and eventually saturates. Hawking pair production can generate entanglement in a nonstationary setting; this should not be confused with a change in the total left-right entanglement of an already stationary Hartle-Hawking state under independent evolution of its two sides. We ask whether non-perturbative Euclidean wormhole contributions could provide an additional entanglement-changing channel beyond such independent evolution. As an illustrative comparison of exponential weights, the Boltzmann factor for Hawking radiation is $\sim e^{- \omega/T}$, where $\omega$ is the energy of emitted particles and $T$ is the Hawking temperature, while the corresponding estimate for the wormhole exponent in the present prescription is
\begin{eqnarray}
B_{\mathrm{wh}} \equiv 2(S_{\mathrm{AdS}} - S_{\mathrm{wh}}) \simeq 0.32 \pi \ell^{2} \left( \frac{a_{0}}{\ell} \right)^{5/2}.
\end{eqnarray}
For an illustrative Hawking mode with $\omega/T \sim 1$, the wormhole contribution need not be more strongly suppressed at the level of these exponential factors if
\begin{eqnarray}\label{eq:a05}
a_{0}^{5} \lesssim \ell,
\end{eqnarray}
or approximately,
\begin{eqnarray}
a_{\mathrm{min}}^{5} \lesssim a_{\mathrm{max}}.
\end{eqnarray}
Note that we assumed Planck units. Within this crude approximation, for $a_{\mathrm{max}} \simeq \ell \gg 1$ and $a_{\mathrm{min}} \ll a_{\mathrm{max}}$, there can be parameters satisfying $a_{\mathrm{min}}^{5} \lesssim a_{\mathrm{max}}$. This is merely an estimate of exponential suppression in an illustrative wormhole model, not a comparison of actual transition rates or a sufficient condition for a net decrease in entropy.\footnote{We note a tension in this estimate. Eq.~(\ref{eq:a05}) requires a small wormhole, $a_{0} \lesssim \ell^{1/5}$ in Planck units (e.g., $a_{0} \lesssim 10^{2}$ for $\ell \sim 10^{10}$). For such small wormholes, Coleman's argument applies most directly: their effects may be absorbed into the redefinition of local coupling constants ($\alpha$-parameters) rather than acting as a genuinely non-local channel \cite{Coleman:1988tj}. Conversely, large wormholes, for which the local description is less applicable, are strongly suppressed. Identifying the parameter range in which the channel is both unsuppressed and genuinely non-local remains an interesting open question.}

\begin{figure}[h]
\begin{center}
\includegraphics[scale=0.6]{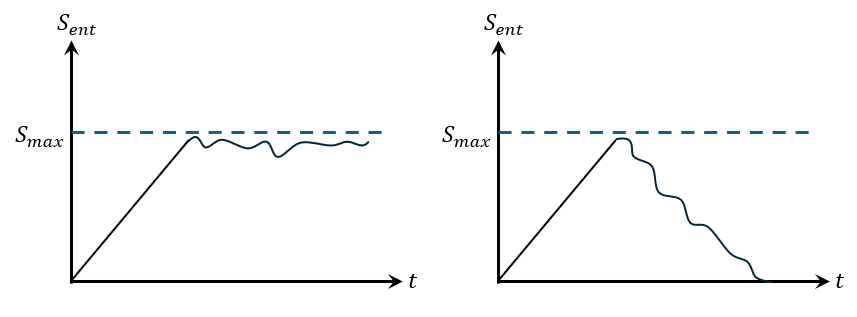}
\caption{\label{fig:fig6}Schematic possibilities for the evolution of entanglement entropy in a two-sided black hole in anti-de Sitter space, assuming that the entropy has approached a saturation value $S_{\mathrm{max}}$. Left: weak non-perturbative entanglement-changing contributions may induce fluctuations around saturation. Right: a sufficiently strong entanglement-decreasing channel may lead to a systematic decrease. The curves, including the zero-entropy endpoint in the right panel, are purely illustrative and do not represent a quantitative prediction.}
\end{center}
\end{figure}

Once the two-sided black hole has approached entanglement saturation, a weak non-perturbative channel may induce fluctuations of the entropy around its saturation value (left panel of Fig.~\ref{fig:fig6}). Alternatively, if the entanglement-decreasing channel is sufficiently strong compared with the processes that replenish entanglement, a systematic decrease in the entropy is conceivable (right panel of Fig.~\ref{fig:fig6}). The figure is intended to visualize these two theoretical possibilities; neither the time dependence of the curves nor the final value of the entropy is derived from the action comparison above.

A quantitative description would require a specific black hole and wormhole model, the corresponding transition rates, and the entanglement change associated with each process. Such a dynamical calculation is beyond the scope of this work and is left for future studies.

\section{\label{sec:dis}Discussion}

In this paper, we have discussed two analytic continuations of Euclidean solutions with a positive cosmological constant. One way is to analytically continue to Lorentzian de Sitter space, while the other way is to Euclidean anti-de Sitter space. The analytic continuation to anti-de Sitter is allowed because, along the complex contour, the imaginary part of the metric dominates the real part. If we further extend this idea to Euclidean wormholes by complexifying all fields and introducing matter-field dynamics, equivalently, by introducing fuzzy instantons, we can construct the creation of two de Sitter universes from nothing; the same steepest-descent can be interpreted as a complex contour connecting two asymptotic anti-de Sitter boundaries.

Since this Euclidean wormhole connects two asymptotic anti-de Sitter boundaries, this instanton can explain the interaction between them; hence, a 2-to-2 scattering problem can be well-defined, and Euclidean instantons can approximate this process. Creating two de Sitter universes can produce an entangled state. Under the assumption in Sec.~\ref{sec:ent}~A, the two asymptotic anti-de Sitter boundaries inherit the corresponding entanglement. This explains that the Euclidean path integral provides a mechanism for two boundaries to interact, thereby increasing or decreasing their entanglement. This is possible because the Euclidean path integral is a non-perturbative description over the entire spacetime and can therefore capture global interactions.

The relative semiclassical weights depend on the underlying instanton structure. For the fuzzy instantons considered here, our prescription suggests a possible entanglement-decreasing channel. As a qualitative application, we considered a two-sided black hole in anti-de Sitter space whose entanglement has approached saturation through its prior dynamics. Although independent unitary evolution of the two sides preserves their total entanglement, an additional non-perturbative interaction associated with Euclidean wormholes could, in principle, modify the entanglement structure. The entropy might then fluctuate around saturation or, if the decreasing channel is sufficiently strong, decrease systematically. These are theoretical possibilities rather than predictions of the real-time evolution; their realization depends on the admissible wormhole saddles and the detailed dynamics, which we leave for future work.

Lastly, the most interesting question is whether we can apply this mechanism to evaporating black holes. This work is limited to the interaction between two asymptotic anti-de Sitter boundaries that may lie on opposite sides of the Einstein-Rosen bridge; however, extending this interaction beyond the event horizon would provide a powerful clue for resolving the information loss paradox. We will leave this interesting topic for future work. In addition, it is also interesting to ask whether a similar non-local interaction can be applied to the asymptotic de Sitter space. How can we embed the Euclidean wormhole contributions in terms of canonical quantum gravity? We also leave these topics for future work.

\newpage

\section*{Acknowledgment}
DY was supported by the National Research Foundation of Korea (NRF) grant funded by the Korean government (No.~RS-2026-25476711). KL was supported by the YST fellowship at the Asia Pacific Center for Theoretical Physics (APCTP) through the Korean Government's Science and Technology Promotion Fund and Lottery Fund.

\section*{Appendix: The entanglement entropy computation with Euclidean wormholes}

In a spatially closed universe, massless scalar perturbations $f(\tau)$ in mode $(n,l,m)$, which denote the indices of a scalar hyperspherical harmonic on a unit 3-sphere, have the action:
\begin{equation}\label{snlm}
    \begin{aligned}
        S_{nlm}
        =
        \frac{1}{2}
        \int_{\mathcal{C}(\tau_{\mathrm{I}},\tau_{\mathrm{II}})} d\tau
        a^3
        \left(
        \dot{f}^2
        +
        \frac{n^2-1}{a^2}f^2
        \right),
    \end{aligned}
\end{equation}
where $\tau$ is generally complex-valued and $\mathcal{C}(\tau_{\mathrm{I}},\tau_{\mathrm{II}})$ is a contour in the complex-$\tau$ plane with boundaries $\tau_{\mathrm{I,II}}$.

\subsection{Entanglement on the Euclidean wormhole segment}

A Euclidean wave function is obtained when $\tau_{\mathrm{I,II}}\in\mathbb{R}$, assuming $\tau_{\mathrm{II}}=-\tau_{\mathrm{I}}<\tau_{\mathrm{I}}$. In this case, a simple choice of contour is $\mathcal{C}(\tau_{\mathrm{I}},\tau_{\mathrm{II}})=[\tau_{\mathrm{II}},\tau_{\mathrm{I}}]$, which lies on the real-line of $\tau$, and the on-shell wave function becomes
\begin{equation}\label{wavefunction}
    \begin{aligned}
        \Psi_{nlm}(f_{\mathrm{I}},f_{\mathrm{II}})
        :=
        e^{-S_{nlm}}
        =
        e^{-\frac{1}{2}
        \left.
        a^{3}(\tau)
        \dot{f}(\tau)f(\tau)
        \right|_{\tau_{\mathrm{II}}}^{\tau_{\mathrm{I}}}},
    \end{aligned}
\end{equation}
which can be rewritten in the form of an entangled state \cite{Chen:2025kwx}:
\begin{equation}\label{wavefunction-mehler}
    \begin{aligned}
        \Psi_{nlm}(f_{\mathrm{I}},f_{\mathrm{II}})
        =
        \mathrm{exp}
        \left(
        -
        \frac{(1+z^2)(F_{\mathrm{I}}^2+F_{\mathrm{II}}^2)-4zF_{\mathrm{I}}F_{\mathrm{II}}}{2(1-z^{2})}
        \right),
    \end{aligned}
\end{equation}
where $F_{\mathrm{I,II}}=c^{-1}a_{\mathrm{I,II}}^{3/2}f_{\mathrm{I,II}}$, $c$ is a constant, and $z$ is a wormhole geometry-dependent squeezing parameter characterizing the entanglement between perturbations on the two boundaries $\tau_{\mathrm{I,II}}$.

In general, the squeezing parameter $z$ can be determined by \cite{Lin:2026}
\begin{equation}\label{z-wavefunction}
    \begin{aligned}
        z^{2} 
        =
        1
        -
        \left(
        \frac{1}{\pi}
        \int_{-\infty}^{\infty}
        dF_{\mathrm{I}}dF_{\mathrm{II}}
        e^{-F_{\mathrm{I}}^{2}/2}
        e^{-F_{\mathrm{II}}^{2}/2}
        \Psi_{nlm}
        \right)^{2}.
    \end{aligned}
\end{equation}

However, when solving the on-shell perturbations $f(\tau)$ by
\begin{equation}
    \begin{aligned}
        f(\tau)
        =
        AG(\tau)
        +
        BD(\tau),
        \quad
        A,B=\mathrm{const.},
    \end{aligned}
\end{equation}
subjected to the Dirichlet boundary conditions: $f(\tau_{\mathrm{I,II}})=f_{\mathrm{I,II}}$, $z$ can be determined alternatively by
\begin{equation}\label{general-z}
    \begin{aligned}
        z
        &=
        \left(
        \frac{
        G'(\tau_{\mathrm{I}})G(\tau_{\mathrm{I}})
        -
        D'(\tau_{\mathrm{I}})D(\tau_{\mathrm{I}})
        }{
        G'(\tau_{\mathrm{I}})D(\tau_{\mathrm{I}})
        -
        D'(\tau_{\mathrm{I}})G(\tau_{\mathrm{I}})
        }
        \right)
        \pm
        \sqrt{\left(
        \frac{
        G'(\tau_{\mathrm{I}})G(\tau_{\mathrm{I}})
        -
        D'(\tau_{\mathrm{I}})D(\tau_{\mathrm{I}})
        }{
        G'(\tau_{\mathrm{I}})D(\tau_{\mathrm{I}})
        -
        D'(\tau_{\mathrm{I}})G(\tau_{\mathrm{I}})
        }
        \right)^{2}-1},
    \end{aligned}
\end{equation}
where $\{G(\tau),D(\tau)=G(-\tau)\}$ are two Euclidean basis solutions to the equation of motion of $f(\tau)$.

For example, let us consider a toy model wormhole background considered in \cite{Chen:2025kwx}
\begin{equation}\label{BD-bases}
    \begin{aligned}
        G(\tau)
        &=
        \Theta(\tau)rg(\tau)
        +
        \Theta(-\tau)r^{-1}d(-\tau),
        \\
        D(\tau)
        &=
        \Theta(\tau)r^{-1}d(\tau)
        +
        \Theta(-\tau)rg(-\tau),
    \end{aligned}
\end{equation}
where\footnote{In contrast to \cite{Chen:2025kwx,Lin:2026}, in this paper, we define $e^{-in\pi/2}$ in $g(\tau)$ and $e^{+in\pi/2}$ in $d(\tau)$, and perform analytic continuation in the convention: $\tau=\pm (\tau_{*}\pm it_{\mathrm{I,II}})$. In this case, $g(\tau_{*}+it_{\mathrm{I}})$ becomes a negative frequency mode function, and $d(\tau_{*}+it_{\mathrm{I}})$ becomes a positive frequency mode function \cite{Chen:2024ckx} in universe $\mathrm{I}$, etc. }
\begin{equation}\label{g,d-wh}
    \begin{aligned}
        g(\tau)
        &=
         \frac{e^{-\frac{in\pi}{2}}\lambda}{2^{n}\sqrt{2n(n^{2}-1)}}
    \frac{\left[n+\cos(\lambda(\tau+\delta))\right]\sin^{n-1}(\lambda(\tau+\delta))}{\cos^{2n}(\lambda(\tau+\delta)/2)},
        \\
        d(\tau)
        &=
        \frac{e^{+\frac{in\pi}{2}}\lambda}{2^{n}\sqrt{2n(n^{2}-1)}}
    \frac{\left[n-\cos(\lambda(\tau+\delta))\right]\sin^{n-1}(\lambda(\tau+\delta))}{\sin^{2n}(\lambda(\tau+\delta)/2)},
    \\
    \frac{1}{r_{n}^2}
    &:=
    \frac{1}{r^{2}e^{-in\pi}}
    =
    \left(\frac{n+\cos \lambda\delta}{n-\cos\lambda\delta}\right)\tan^{2n} \left(\frac{\lambda\delta}{2}\right)
    <
    1,
    \end{aligned}
\end{equation}
then, at $\tau_{\mathrm{I,II}}=\pm \tau_{*}:=\pm(\pi/2\lambda-\delta),\tau_{*}>0$, the squeezing parameter is
\begin{equation}\label{z-bd}
    z
    =
    \frac{r^{-1}d(\tau_{\mathrm{I}})}{rg(\tau_{\mathrm{I}})}
    =
    \frac{1}{r_{n}^2}
    =
    \left(\frac{n+\cos \lambda\delta}{n-\cos\lambda\delta}\right)\tan^{2n} \left(\frac{\lambda\delta}{2}\right).
\end{equation}

The entanglement entropy is 
\begin{equation}\label{ee}
    S_{\mathrm{vN}}
    =
    \sum_{nl m}
    \left(
    \ln|\alpha_{n}|^{2}
    -
    |\beta_{n}|^{2}
    \ln\left|\frac{\beta_{n}}{\alpha_{n}}\right|^{2}
    \right),
\end{equation}
where the Bogoliubov coefficients $\{\alpha_{n},\beta_{n}\}$ are determined by $z=-\bar{\beta}_{n}/\alpha_{n}$ and $|\alpha_{n}|^2-|\beta_{n}|^2=1$. When $\beta_{n}=0$, the wave function in Eq.~\eqref{wavefunction} becomes a product state describing disentangled perturbations on top of two independent no-boundary instantons.

\subsection{Entanglement on the Lorentzian dS segments}

Upon continuation to complex endpoint times, a Lorentzian wave function is obtained. For the symmetric endpoint choice $\tau_{\mathrm{I}}=\tau_{*}+it_{\mathrm{I}}$ and $\tau_{\mathrm{II}}=-\tau_{\mathrm{I}}$, the complex Gaussian kernel can be formally parameterized as in Eq.~\eqref{wavefunction-mehler}, with the analytically continued parameter
\begin{equation}\label{general-z-lorentz}
    \begin{aligned}
        z(t_{\mathrm{I}})
        &=
        \left(
        \frac{
        G'(\tau_{*}+it_{\mathrm{I}})G(\tau_{*}+it_{\mathrm{I}})
        -
        D'(\tau_{*}+it_{\mathrm{I}})D(\tau_{*}+it_{\mathrm{I}})
        }{
        G'(\tau_{*}+it_{\mathrm{I}})D(\tau_{*}+it_{\mathrm{I}})
        -
        D'(\tau_{*}+it_{\mathrm{I}})G(\tau_{*}+it_{\mathrm{I}})
        }
        \right)
        \\
        &\quad
        \pm
        \sqrt{\left(
        \frac{
        G'(\tau_{*}+it_{\mathrm{I}})G(\tau_{*}+it_{\mathrm{I}})
        -
        D'(\tau_{*}+it_{\mathrm{I}})D(\tau_{*}+it_{\mathrm{I}})
        }{
        G'(\tau_{*}+it_{\mathrm{I}})D(\tau_{*}+it_{\mathrm{I}})
        -
        D'(\tau_{*}+it_{\mathrm{I}})G(\tau_{*}+it_{\mathrm{I}})
        }
        \right)^{2}-1},
    \end{aligned}
\end{equation}
where $':=d/dt_{\mathrm{I}}$. Although the analytically continued parameter $z(t_{\mathrm{I}})$ is generally time-dependent, it is a complex Gaussian-kernel parameter and does not necessarily coincide with the parameter determining the Schmidt coefficients of the normalized Lorentzian state. In particular, if the two classicalized Lorentzian universes evolve independently and unitarily, their left-right entanglement entropy is preserved; Eq.~\eqref{ee} cannot in general be applied directly to the continued $z(t_{\mathrm{I}})$.

\begin{figure}[h]
\begin{center}
\includegraphics[scale=0.4]{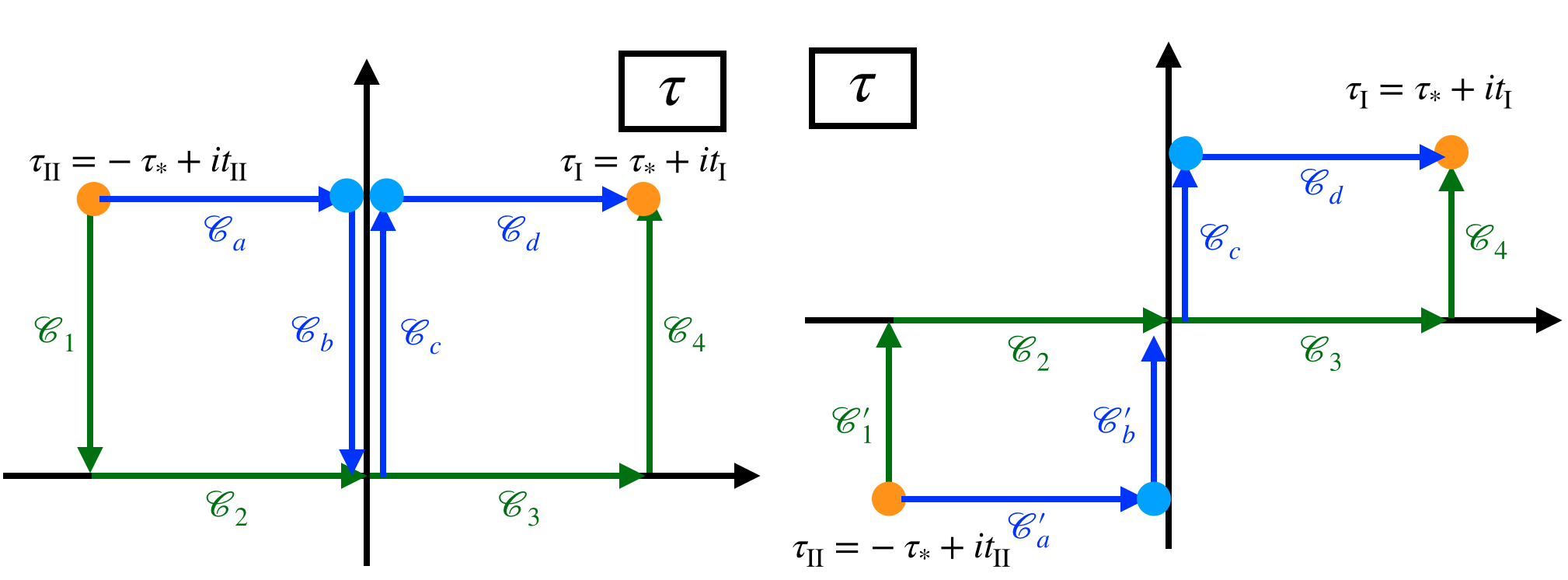}
\caption{\label{fig:contour}Possible contours for the action, Eq.~\eqref{snlm}, of perturbations $f(\tau)$ in mode $(n,l,m)$ in the complex-$\tau$ plane. The arrows indicate the direction of integration, while the causal time is assumed to flow upward in $\mathrm{Re}(\tau)>0$ and flow downward in $\mathrm{Re}(\tau)<0$. For fixed endpoints, the blue and green contours yield the same action if they are related by an analytic deformation on the relevant sheet. Eq.~\eqref{general-z-lorentz} formally parameterizes the Gaussian kernel for the symmetric Lorentzian endpoint choice. The two end points (dS boundaries) of the integral are denoted by the orange circles, at which $\tau_{\mathrm{I,II}}=\pm(\tau_{*}\pm it_{\mathrm{I,II}})$ ($t_{\mathrm{II}}\geq 0$ on the left panel and $t_{\mathrm{II}}\leq 0$ on the right panel), and the boundaries of EAdS are denoted by the blue circles.  }
\end{center}
\end{figure}

According to the Cauchy integral theorem, for fixed endpoints and an analytic on-shell integrand in Eq.~\eqref{snlm}, contours that can be continuously deformed into one another without crossing singularities on the relevant sheet yield the same action. In Fig.~\ref{fig:contour}, we assume that $t_{\mathrm{I}}$ flows in the same direction as the causal/global time, whereas $t_{\mathrm{II}}$ flows opposite to the causal/global time.

According to the left panel in Fig.~\ref{fig:contour}, $\mathcal{C}_{1}\cup\mathcal{C}_{2}\cup\mathcal{C}_{3}\cup\mathcal{C}_{4}$ consists of two Lorentzian dS segments ($\mathcal{C}_{1}$: causally contracting dS; $\mathcal{C}_{4}$: causally expanding dS) and a Euclidean wormhole ($\mathcal{C}_{2}\cup\mathcal{C}_{3}$). The alternative representation $\mathcal{C}_{a}\cup\mathcal{C}_{b}\cup\mathcal{C}_{c}\cup\mathcal{C}_{d}$ consists of two complex segments ($\mathcal{C}_{a,d}$) and two Euclidean AdS segments ($\mathcal{C}_{b}$: causally contracting EAdS; $\mathcal{C}_{c}$: causally expanding EAdS). The right panel illustrates a different choice, with both EAdS segments causally expanding. Opposite orientations of the radial contours alone do not guarantee cancellation of the perturbation actions, since the on-shell fields and their boundary data must also be taken into account. Moreover, Eq.~\eqref{general-z-lorentz} was obtained for symmetric endpoints and does not establish equality of entanglement for different endpoint choices. These contour representations motivate the possibility that the entanglement structure is preserved under continuation from dS to EAdS. Establishing this equivalence, however, requires an explicit analysis of the normalized perturbation wave functions and boundary contributions. We leave this detailed analysis for future work.

\end{document}